\documentclass[a4paper,11pt]{article} 

\usepackage{jheppub}
\usepackage{graphicx}
\usepackage{amssymb}
\usepackage{amsmath}
\usepackage{hyperref}

\newcommand{\lSe}{\lambda_{S2}}
\newcommand{\lHS}{\lambda_{S1}}
\newcommand{\meta}{m_{H^0}}
\newcommand{\Rs}{\mathcal{R}}
\newcommand{\Ss}{\mathcal{R}_{\rm now}}

\title{\boldmath Multi-phase criticality with inert doublet dark matter}

\author[a]{Kristjan Kannike,}

\author[a]{Niko Koivunen,}

\author[1,a,b]{Vin\'{i}cius Padovani,\note{Corresponding author.}}

\author[a]{Daniele Rizzo}

\affiliation[a]{National Institute of Chemical Physics and Biophysics, \\ R\"{a}vala 10, 10143 Tallinn, Estonia}

\affiliation[b]{School of Science, Tallinn University of Technology, \\ Ehitajate tee 5, Tallinn, 19086, Estonia}

\emailAdd{Kristjan.Kannike@cern.ch} 

\emailAdd{Niko.Koivunen@kbfi.ee} 

\emailAdd{vinipadovani@kbfi.ee} 

\emailAdd{daniele.rizzo@kbfi.ee}

\abstract{
We study the classically scale-invariant inert doublet model, extended with a real singlet dilaton and three right-handed neutrinos. We consider dynamical symmetry breaking near a multi-critical point, which lies on the boundary between two different symmetry-breaking phases. There the Higgs boson is naturally light, and quantum corrections beyond the usual Gildener--Weinberg approximation become relevant. The three right-handed neutrinos obtain Majorana masses from the vacuum expectation value of the dilaton, generating the light neutrino masses through the type-I seesaw. The inert doublet provides a dark-matter candidate with a multi-TeV mass. Its annihilation receives a large Sommerfeld enhancement from dilaton and electroweak-boson exchange, both at freeze-out and today, which makes the dark matter detectable in indirect-detection experiments: H.E.S.S.\ excludes almost the whole perturbatively reliable region for cuspy profiles, leaving a cored Galactic halo, which CTA can probe. The dilaton phase transition is strongly supercooled. Where the transition tunnels, it is observable at LISA for most of the parameter space, while elsewhere it is triggered by the quark condensate at the QCD scale. DARWIN, LISA and CTA together probe 95\% of the viable region.}

\begin{document}

\maketitle
\flushbottom

\section{Introduction\label{sec:intro}}

The Higgs boson, discovered at the LHC in 2012~\cite{CMS:2012qbp,ATLAS:2012yve}, is much lighter than the heaviest possible scales in Nature. Classical scale invariance, where the electroweak scale is generated through dimensional transmutation~\cite{Coleman:1973jx},  offers a possible explanation for this hierarchy problem. In the case of several scalar fields, the tree-level potential has a flat direction~\cite{Gildener:1976ih,Kannike:2019upf,Kannike:2020ppf} along which one-loop effects break the scale symmetry and produce a light dilaton, the pseudo-Goldstone boson of classical scale invariance.

The multi-phase criticality principle (MPC)~\cite{Kannike:2020qtw,Kannike:2021iyh} links the small Higgs mass to the boundary between two phases of dynamical symmetry breaking where the effective Higgs mass term has a different sign. Near the boundary, the induced Higgs mass term is small. There, extra quantum effects become important and the Higgs boson can be lighter than the other mass scales~\cite{Kannike:2021iyh,Huitu:2022fcw,Kannike:2022pva}. The dynamical symmetry breaking can be driven by scalar dark matter (DM), e.g.\ a real singlet~\cite{Kannike:2022pva}, which ties the DM mass and relic density to the Higgs sector. 

An effective-field-theory (EFT) view of
these scenarios was given in Ref.~\cite{Kannike:2025ykx}, showing that if the driving field does not get a vacuum expectation value (VEV) and the assumed hierarchy holds over the field ranges considered, an EFT is, strictly speaking, not needed. Ref.~\cite{Arteaga:2024vde} studies the phase transition, gravitational waves and primordial black holes in a singlet realization. A related scenario in which scalar DM triggers the breaking of classical scale invariance, with a gravitational-wave signal, was studied in Ref.~\cite{Kang:2020jeg}.

While all realizations so far use real singlets, we consider an MPC extension of the inert doublet model (IDM) \cite{Deshpande:1977rw,Barbieri:2006dq,LopezHonorez:2006gr}. Ref.~\cite{Kannike:2022pva} revisited the two-singlet model of Ref.~\cite{Ishiwata:2011aa,Gabrielli:2013hma}
beyond the Gildener--Weinberg approximation. Phase transitions and gravitational waves in the IDM without scale invariance, including multi-step transitions, were studied in Ref.~\cite{Benincasa:2022elt}. Classically scale-invariant models with an inert doublet have been studied with a gauged $U(1)$~\cite{Plascencia:2015xwa} and in scotogenic form~\cite{Ma:2006km,Ahriche:2016cio,Ahriche:2016ixu,Guo:2018iix,Soualah:2021xbn,Ahriche:2021frb,Ahriche:2023hho,Suematsu:2026qiw}.
A strongly supercooled transition was computed for a conformal scotogenic model in Ref.~\cite{Borah:2022cdx}. Classically scale-invariant type-I seesaw models without
an inert doublet were studied in Refs.~\cite{Khoze:2016zfi,Brdar:2018vjq}. As in other scale-invariant models with fermions coupled to the dilaton~\cite{Brdar:2018vjq,Borah:2022cdx},
positivity of the dilaton mass requires the right-handed neutrinos to be lighter than the bosons that drive
the breaking. 

Our scalar sector comprises the Higgs doublet $H_1$, an inert doublet $H_2$ and the dilaton singlet $S$. Large portal couplings to the inert doublet generate the symmetry breaking. We study the dependence of the DM phenomenology and gravitational-wave signals on the ratio of the dilaton VEV $w=\langle S\rangle$ to the Higgs VEV, $w/v$, and on the parameter range from near the multi-phase critical point -- where the Higgs mass is generated by the running of the portal $\lambda_{S1}$ between the Standard Model (SM) Higgs and the dilaton -- toward the Gildener--Weinberg limit. The light neutrinos acquire mass through the type-I seesaw~\cite{Minkowski:1977sc,Yanagida:1979as,Gell-Mann:1979vob,Mohapatra:1979ia}.

The observed relic abundance~\cite{Planck:2018vyg} can be obtained for two different DM masses at fixed $w/v$: a lower mass branch similar to the vanilla IDM and an upper branch, with heavier DM, dominated by the dilaton channel. The lower branch survives the LZ~(2024) direct-detection limit~\cite{LZ:2024zvo} only at a blind spot, while for the upper branch direct-detection bounds are much less constraining. Dilaton exchange, together with that of the electroweak bosons, produces a Sommerfeld enhancement that reduces the relic abundance by a factor of 2--5 on the upper branch. The present-day annihilation signal, enhanced by the same mechanism, is excluded by H.E.S.S.~\cite{HESS:2022ygk,HESS:2026ila} for cuspy profiles over almost the whole reliable region.

We give a complete treatment of the cosmological
phase transitions in the early Universe: the finite-temperature effective
potential beyond the high-temperature expansion, percolation and completion, the bubble-wall velocity
from the Boltzmann equations, and the gravitational-wave signal at LISA. 
The dilaton transition is strongly supercooled. The dominant theoretical uncertainty is the treatment of the effective potential at leading-log order, as found in other models~\cite{Croon:2020cgk,Kierkla:2023von}, which we quantify with a fixed-scale scheme and two renormalization-group (RG) improved schemes. Where the transition tunnels, it is visible at LISA for most
of the parameter space. Where it does not, it is triggered by the QCD condensate without an observable gravitational-wave signal.

We show that direct and indirect DM detection and gravitational-wave signals are complementary: DARWIN, LISA and CTA together reach 95\% of the viable region.

The paper is organized as follows. Section~\ref{sec:model} introduces the model and the critical
point. Section~\ref{sec:symmetry} describes symmetry breaking. Section~\ref{sec:relic} determines the DM mass from the relic density, which has two branches. Section~\ref{sec:constraints} confronts the two branches with Higgs data and with direct and
indirect detection. Sections~\ref{sec:PT}--\ref{sec:GW} follow the cosmological history that the
viable region implies. Different observational probes are combined in Sec.~\ref{sec:compl}. Our conclusions are presented in Sec.~\ref{sec:summary}.

\section{The model\label{sec:model}}

The scalar sector of the model contains the Higgs doublet $H_1$, the inert doublet $H_2$~\cite{Deshpande:1977rw,Barbieri:2006dq,LopezHonorez:2006gr} and the real singlet $S$, with the doublets in the unitary gauge given by
\begin{equation}
    H_1 = 
    \begin{pmatrix}
        0 \\ \frac{h}{\sqrt{2}}
    \end{pmatrix},
    \qquad
   H_2 = 
   \begin{pmatrix}
       H^+
       \\
       \frac{H^0 + i A^0}{\sqrt{2}}
   \end{pmatrix}.
\end{equation}
We impose a $\mathbb{Z}_2$ symmetry under which the inert doublet $H_2$ is odd and all other fields are even. The most general classically scale-invariant potential is
\begin{align}
V_0 &= \lambda_1 (H_1^\dagger H_1)^2 + \lambda_2 (H_2^\dagger H_2)^2 +
    \lambda_3 (H_1^\dagger H_1) (H_2^\dagger H_2) + \lambda_4 (H_1^\dagger H_2) (H_2^\dagger H_1)\notag\\
&\quad + \frac{\lambda_5}{2} \big[(H_1^\dagger H_2)^2 + (H_2^\dagger H_1)^2\big]
 + \frac{\lambda_S}{4} S^4 + \frac{\lambda_{S1}}{2} S^2 (H_1^\dagger H_1) + \frac{\lambda_{S2}}{2} S^2 (H_2^\dagger H_2).
\label{eq:V0}
\end{align}
The $\mathbb{Z}_2$-even neutral fields obtain VEVs $\langle h \rangle = v$ and $\langle S \rangle = w$ through symmetry breaking, after which the physical mass spectrum comprises the SM-like $h$ and singlet-like $S$ (we reuse the symbols for the mass eigenstates), the $\mathbb{Z}_2$-odd neutral fields $H^0$ and $A^0$ and the charged scalar $H^\pm$. We take $H^0$ as our DM candidate without loss of generality.
We introduce three heavy right-handed neutrinos $N_i$, whose Yukawa couplings are given by
\begin{equation}
\mathcal{L}\supset Y_N^{ij}\,\bar L_i\tilde H_1 N_j+\frac12\,Y_S^{ij}\,S\,\overline{N_i^c}N_j+{\rm h.c.},
\label{eq:Yuk}
\end{equation}
where $\tilde H_1=i\sigma_2H_1^*$.

\section{Symmetry breaking and mass spectrum\label{sec:symmetry}}

The one-loop effective potential for bosons $b$ and fermions $f$ is given by
\begin{equation}
V_1 = \frac{1}{64\pi^2}\Big[\sum_bn_bm_b^4\Big(\ln\frac{m_b^2}{Q^2}-c_b\Big)
-\sum_fn_fm_f^4\Big(\ln\frac{m_f^2}{Q^2}-\frac{3}{2}\Big)\Big],
\end{equation}
where $m_{b,f}$ are tree-level field-dependent masses, $n_{b,f}$ are the degrees of freedom and $c_b = 3/2$ for scalars and fermions and $c_b = 5/6$ for vector bosons.

For the fields that get VEVs, the tree-level potential is 
\begin{equation}
  V_0=\frac{\lambda_1}{4}h^4+\frac{\lHS}{4}h^2S^2+\frac{\lambda_S}{4}S^4. 
  \label{eq:V:0:bkgrnd}
\end{equation}

Taking into account only the dominant masses, we have
\begin{equation}
V_1 \approx \frac{1}{64\pi^2} \sum_{\phi} m_\phi^4 \Big(\ln\frac{m_\phi^2}{Q^2}- \frac{3}{2}\Big) - \frac{1}{64\pi^2}\ 2 \sum_i M_{N_i}^4\Big(\ln\frac{M_{N_i}^2}{Q^2}-\frac{3}{2}\Big),
\end{equation}
where $\phi = H^0, A^0, H^+, H^-$.
The scale $Q$ is fixed by the vacuum. With $\lambda_S=0$ at $Q$, along $h=0$ at
$T=0$ (where $\lambda_{S1}$ does not enter at tree level), the
potential is
\begin{gather}
V=AS^4+BS^4\ln\frac{S^2}{Q^2},\qquad 64\pi^2B = \lSe^2(1-r_{NH}),\notag\\
64\pi^2A=4 \left(\frac{\lSe}{2} \right)^2\left(\ln \frac{\lSe}{2} - \tfrac32\right)-6 Y_S^4\big(\ln Y_S^2-\tfrac32\big),
\label{eq:AB}
\end{gather}
where we have taken the heavy neutrino masses degenerate with a common Yukawa coupling $Y_S$, and define the ratio
\begin{equation}
    r_{NH} = \frac{3}{2} \, \frac{m_N^4}{\meta^4} = 6 \frac{Y_S^4}{\lambda_{S2}^2}.
\end{equation}

The symmetry is broken by the Coleman--Weinberg mechanism~\cite{Coleman:1973jx}. The minimum at $S=w$ requires $Q=w\,e^{1/4+A/(2B)}$ and gives $m_s^2=8Bw^2$. We study the parameter space near the point of criticality between the two phases in theory space where the induced Higgs mass term is either positive or negative, leading to a Higgs boson mass suppressed by beta functions. In the usual Gildener--Weinberg approach~\cite{Gildener:1976ih}, the tree-level potential has a flat direction that is lifted by quantum corrections. In the critical case, one has to take into account deviations from the Gildener--Weinberg scenario~\cite{Alexander-Nunneley:2010tyr,Kannike:2020ppf} due to the relatively large running of the portal coupling $\lambda_{S1}$.

The critical point, where the Higgs mass vanishes, is $\lambda_S(\mu_0) = \lambda_{S1}(\mu_0) = 0$~\cite{Kannike:2021iyh,Kannike:2022pva}. With this choice of couplings, there is a flat direction along the $S$-axis. Near the flat direction, we parametrize the field-dependent couplings in the RG-improved potential as~\cite{Kannike:2022pva}
\begin{equation}
\lambda_S^{\rm eff}(S) = \frac{\beta_{\lambda_S}}{(4\pi)^2} \ln\frac{S^2}{\mu_0^2},\qquad
\lambda_{S1}^{\rm eff}(S) = \frac{\beta_{\lambda_{S1}}}{(4\pi)^2} \left[\ln\frac{S^2}{\mu_0^2} + \ln R + \tfrac12\right],
\label{eq:run:lambdas}
\end{equation}
where the parameter $\ln R$ measures the
offset between the two zeros: $\lambda_S^{\rm eff}$ vanishes at $S=\mu_0$, while $\lambda_{S1}^{\rm eff}$
vanishes at $S^2=\mu_0^2e^{-1/2}/R$. At $\ln R = 0$, the effective Higgs mass term changes sign. Along the flat direction, the minimum is at $w=\mu_0e^{-1/4}$. The VEV of the singlet $S$ induces a negative Higgs mass term via a negative $\lambda_{S1}^{\rm eff}$ coupling.\footnote{Although the tree-level potential $V_0(h,S)$ is unbounded from below near the flat direction, where $V_0(0,S)=0$, this is cured by the one-loop potential.}

The CP-even mass matrix in the basis $(h,S)$ is\footnote{With $v\neq0$ the
$h^2 S^2$ term shifts the dilaton VEV by a relative amount of order $v^2/w^2$, which is taken into account in the $m^2_{SS}$ entry for consistency. This yields at most a few-percent correction to the masses and accounts for the difference between Eq.~\eqref{eq:M2} and Eq.~(A.2) of Ref.~\cite{Kannike:2022pva}.}
\begin{equation}
\mathcal M^2=\begin{pmatrix} m_{hh}^2 & -\dfrac{1+\ln R}{\ln R}\,\dfrac{v}{w}\,m_{hh}^2\\[2mm]
-\dfrac{1+\ln R}{\ln R}\,\dfrac{v}{w}\,m_{hh}^2 & m_{s0}^2+\dfrac{v^2}{w^2}\,m_{hh}^2\end{pmatrix},
\label{eq:M2}
\end{equation}
where $m_{hh}^2=-\frac{\beta_{\lambda_{S1}}}{(4\pi)^2}\,w^2\ln R$ and $m_{s0}^2=2 \frac{\beta_{\lambda_S}}{(4\pi)^2} w^2$. 
We fix $m^2_{hh}$, that is $\lambda_{S1}(Q)$, by requiring the Higgs-like eigenvalue of $\mathcal M^2$ to produce $m_h=125.2$~GeV, and $\lambda_1$ by requiring $v=246.22$~GeV. The Higgs mass is thus generated by the running
of $\lambda_{S1}$ for $\ln R<0$. 

The dominant terms in the one-loop beta functions that enter Eq.~\eqref{eq:run:lambdas}, computed with RGBeta~\cite{Thomsen:2021ncy}, are given by
\begin{equation}
\beta_{\lambda_S}\supset \lSe^2 - 2\,{\rm Tr}\big[(Y_SY_S^\dagger)^2\big] = \lSe^2-6Y_S^4 ,\qquad
\beta_{\lambda_{S1}}\supset \lSe(2\lambda_3+\lambda_4),
\label{eq:betas}
\end{equation}
with $\beta_\lambda\equiv(4\pi)^2\,d\lambda/d\ln\mu^2$. The combination $\lSe^2-6Y_S^4$
will reappear as the Coleman--Weinberg coefficient of the fixed-scale potential, Eq.~\eqref{eq:AB}. 

The right-handed neutrinos give a contribution to $\ln R$,
\begin{equation}
\Delta \ln R=\ln\frac{\meta^2}{Q^2}-1=\frac{r_{NH}\ln(2r_{NH}/3)}{2(1-r_{NH})},
\end{equation}
so $\ln R \to \ln R - \Delta \ln R$.

Note that the coupling $\lambda_5$ does not enter $\beta_{\lambda_{S1}}$. For that reason, which neutral
$\mathbb{Z}_2$-odd state is the lightest is determined by the sign of $\lambda_5$, independently of the criticality conditions, and
both $H^0$ and $A^0$ could be DM candidates.

\subsection{Spectrum and parametrization}

In terms of the DM mass $\meta^2 = \lSe w^2/2 + \lambda_Lv^2 \approx \lSe w^2/2$, where $\lambda_L\equiv(\lambda_3+\lambda_4+\lambda_5)/2$, the critical-point conditions with these beta
functions give, to a good approximation,
\begin{equation}
\begin{aligned}
\lSe & \simeq \frac{2\meta^2}{w^2}, & 2\lambda_3+\lambda_4 & \simeq \frac{(4\pi)^2 m_{hh}^2}{2\meta^2|\ln R|},
\\
m_{s0}^2 & \simeq \frac{8 \meta^4}{(4\pi)^2 w^2} \left( 1-\frac{\sum_iM_{N_i}^4}{2\meta^4} \right) = \frac{8 \meta^4}{(4\pi)^2 w^2} \left(1- r_{NH} \right). \span \span
\end{aligned}
\label{eq:relations}
\end{equation}

The physical dilaton mass $m_s$ differs from $m_{s0}$ in Eq.~\eqref{eq:M2} at percent level over the viable region. The Higgs VEV contribution to $\meta^2$, i.e.\ $\lambda_Lv^2$, is less than one percent in $m_{H^0}^2$ over the points in our scan, so it can be safely neglected. The mass of the neutral pseudoscalar is
$m_{A^0}^2=m_{H^0}^2-\lambda_5v^2$ and the mass of the charged scalar $m_{H^\pm}^2=m_{H^0}^2-(\lambda_4+\lambda_5)v^2/2$.

To avoid an overly large direct-detection cross section on xenon nuclei via $Z$-boson exchange, we require a mass splitting above $\mu_{\mathcal N}v_{\rm max}^2/2\simeq0.4$~MeV, with $\mu_{\mathcal N}\simeq m_{\rm Xe}$ and $v_{\rm max}\simeq800$~km/s, which we use to fix $\lambda_5$ via $m_{A^0}-m_{H^0}\simeq-\lambda_5v^2/(2m_{H^0})$~\cite{Barbieri:2006dq}.

We take as free parameters $(w, \ln R,\ r_{NH},\ \meta,\ \lambda_L,\ \lambda_5,\ \lambda_2)$. With $v$ and $m_h$ fixed, the first six are equivalent to the physical parameters of the scalar sector: $\meta$ and $w$ fix $\lSe$,
$r_{NH}$ and $\ln R$ fix the dilaton mass and the Higgs--dilaton mixing angle $\theta$, and $\lambda_5$
and $\lambda_L$ fix the $A^0$ and $H^\pm$ splittings. The relic abundance then fixes $\meta$ in terms of the other five. Criticality does not reduce the number of
physical parameters but selects a specific region of the parameter space.

The quartic $\lambda_2$ enters neither the relic density nor direct detection at tree level. It is
bounded from below by vacuum stability: a deeper, $\mathbb{Z}_2$-breaking minimum along $H_2$ is absent only if
$\lambda_2$ stays positive when run down to $m_Z$. The lower bound ranges from 
$\lambda_2(\mu_0)\simeq0.15$ at the perturbativity limit $\lSe\simeq4$ to $\lambda_2(\mu_0)\simeq 0.5$ for the most negative $\lambda_L$ we considered. We also require the $(H_1,H_2)$ potential to be bounded from below at
$\mu_0$~\cite{Deshpande:1977rw,Kannike:2012pe}: $\lambda_3>-2\sqrt{\lambda_1\lambda_2}$ and $\lambda_3+\lambda_4-|\lambda_5|>-2\sqrt{\lambda_1\lambda_2}$. Along the $S$ directions the potential is
bounded by the positive one-loop coefficient $B$ of Eq.~\eqref{eq:AB}.

\subsection{Neutrino masses\label{sec:nu}}

The light neutrino masses are generated via the type-I seesaw mechanism~\cite{Minkowski:1977sc,Yanagida:1979as,Gell-Mann:1979vob,Mohapatra:1979ia}. Scale invariance forbids a bare Majorana mass, so $m_N=Y_S\,w$ with
$w\equiv\langle S\rangle$. For simplicity we consider three degenerate $N_i$ with $Y_S^{ij}=Y_S\,\delta^{ij}$.

Below the scale $m_N$, the seesaw gives the light neutrino mass matrix
\begin{equation}
m_\nu=\frac{v^2}{2}\,Y_N M^{-1} Y_N^T ,\qquad M={\rm diag}(M_{N_1},M_{N_2},M_{N_3}).
\end{equation}
In the Casas--Ibarra parametrization~\cite{Casas:2001sr},
\begin{equation}
Y_N=\frac{\sqrt2}{v}\,U^*\,D_{\sqrt{m}}\,\mathcal{O}^T D_{\sqrt{M}},
\label{eq:CI}
\end{equation}
where $U$ is the lepton mixing matrix,
$D_{\sqrt m}={\rm diag}(\sqrt{m_1},\sqrt{m_2},\sqrt{m_3})$ and $\mathcal{O}$ is a complex orthogonal matrix. For
degenerate $N_i$ and real $\mathcal{O}$, we have
$|Y_N|\sim\sqrt{2m_Nm_\nu}/v\sim10^{-6}$ for $m_N\sim1$~TeV. The $N_i$ decay to $\ell W$, $\nu Z$ and $\nu h$
with $\Gamma_{N_i}\simeq(Y_N^\dagger Y_N)_{ii}M_{N_i}/(8\pi)$.

\section{Dark-matter relic abundance\label{sec:relic}}

\subsection{Relic density at tree level}

Our DM candidate, without loss of generality, is the CP-even neutral inert scalar $H^0$. We compute its tree-level relic abundance with micrOMEGAs~6.3~\cite{Alguero:2023zol}. Dark matter can annihilate into the heavy neutrinos through $H^0H^0\to N_iN_i$ via an
$s$-channel dilaton,
\begin{equation}
\sum_i \sigma v(H^0H^0\to N_iN_i)=\frac{3(\lSe wY_S)^2}{8\pi(4\meta^2-m_s^2)^2} \left(1-\frac{m_N^2}{\meta^2} \right)^\frac{3}{2},
\end{equation}
or into dilaton pairs through the contact interaction $\lSe$. Since $\lSe$
grows with $\meta$ at fixed $w$, it makes $\Omega h^2(\meta)$ non-monotonic. At fixed
$w$, therefore, the relic density curve crosses the DM relic density $\Omega h^2=0.120$ observed by the Planck satellite~\cite{Planck:2018vyg} twice: a lower branch, which
continues the standard inert-doublet solution~\cite{Hambye:2009pw},
and an upper branch with heavier DM. On the upper branch, unlike in the usual IDM case, annihilation into SM particles via the Higgs boson is subdominant. We scan over $(w,\ln R,r_{NH})$ and the $A^0$--$H^0$ splitting, with
$w/v=6$--$40$, $\ln R=-0.1$ to $-10$, $r_{NH}=0.01$--$0.98$ and a splitting of $m_{A^0}-m_{H^0} = 0.002$--$0.5$~GeV.

\subsection{Sommerfeld enhancement\label{sec:somm}}

The dilaton couples to all four components of $H_2$ through the trilinear coupling $\lSe w \simeq 2\meta^2/w$, and exchange of
the light dilaton generates a common attractive Yukawa potential between two inert scalars,
\begin{equation}
V_S(r)=-\frac{\alpha_s}{r}\,e^{-m_sr},\qquad \alpha_s=\frac{(\lSe w)^2}{16\pi\meta^2}=\frac{\lSe}{8\pi}.
\label{eq:VS}
\end{equation}
On the upper branch $\alpha_s\simeq0.1$ and $m_s/\meta\simeq0.1$--$0.3$, so the potential is in the
non-perturbative regime and the annihilation rate is Sommerfeld enhanced, both at freeze-out and today.
Electroweak-boson exchange adds the familiar enhancement of heavy electroweak multiplets. We treat both
together in the coupled-channel formalism of Refs.~\cite{Hisano:2004ds,Garcia-Cely:2015khw}, for the neutral
two-body states $(H^0H^0,A^0A^0,H^+H^-)$. The dilaton and right-handed-neutrino channels project onto the
isospin-singlet state, which is attracted by both the dilaton and the gauge bosons. For an incoming pair $ij$ of inert scalars, $\sigma_{ij}^{\rm SE}(v_{\rm rel})$ is the total annihilation cross section at relative speed $v_{\rm rel}$, summed over final states and including Sommerfeld enhancement (SE). We write $\sigma_{ij}$ for the tree-level cross section without this correction.

At each temperature we average over relative velocities and weight each initial pair by its equilibrium abundance. With $q_i=n_i^{\rm eq}/\sum_k n_k^{\rm eq}$, the effective annihilation rate is
\[
 \langle\sigma_{\rm eff}^{\rm SE}v_{\rm rel}\rangle
 =\sum_{i,j}q_i q_j \langle\sigma_{ij}^{\rm SE}v_{\rm rel}\rangle .
\]

At freeze-out we include both electroweak and dilaton exchange for the three coupled channels above and only dilaton exchange for the other pairs~\cite{Hambye:2009pw}, and define the thermally averaged
enhancement
\begin{equation}
\Rs=\frac{\int_{x_f}^{x_{\max}}dx\,x^{-2}\,\langle \sigma_{\rm eff} ^{\text{SE}} v_{\rm rel}\rangle(x)}{\int_{x_f}^{x_{\max}}dx\,x^{-2}\,\langle\sigma_{\rm eff}v_{\rm rel}\rangle(x)},
\qquad \Omega h^2=\frac{\Omega h^2|_{\rm micrOMEGAs}}{\Rs},
\label{eq:R}
\end{equation}
with $x=\meta/T$, $x_f\simeq24$ and $x_{\max}=2000$, solving for the correct relic abundance $\Omega h^2=0.120$.

\begin{figure}[t]
\centering
\includegraphics[width=\textwidth]{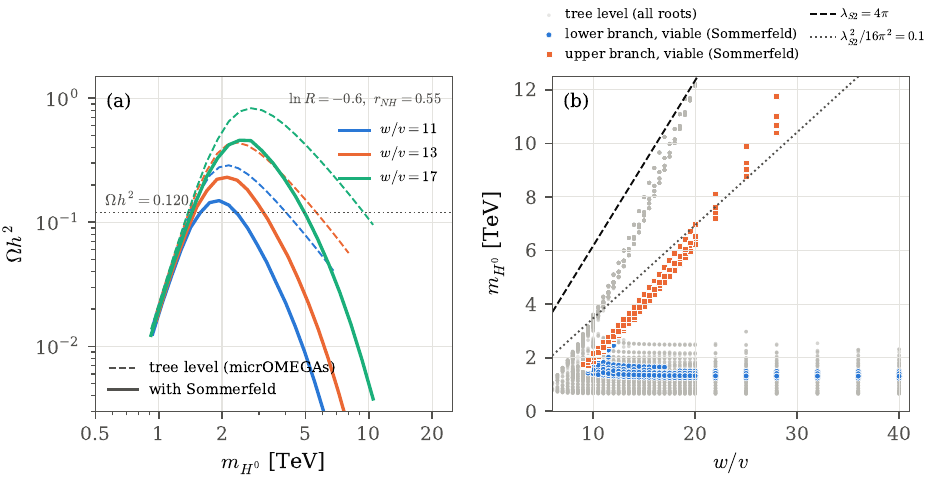}
\caption{(a) Relic abundance against $\meta$ for $\ln R=-0.6$, $r_{NH}=0.55$ and three values of $w/v$, at
tree level (dashed) and with the Sommerfeld effect (solid). (b) Points with correct relic density in the $(w/v,\meta)$ plane:
tree-level (gray) and Sommerfeld-corrected (colored) points that pass the Higgs
signal strength and LZ (2024) constraints. Dashed line: $\lSe=4\pi$. Dotted line: $\lSe^2/16\pi^2=0.1$,
below which points are perturbatively reliable.}
\label{fig:branches}
\end{figure}

On the lower branch $\Rs=1.1$--$1.6$ (median 1.2), while on the
upper branch, where the dilaton dominates both the potential and the annihilation, $\Rs=2.2$--$4.6$ (median
3.3, with 5--95\% ranges). The upper branch therefore moves down by 40--50\% in mass, in line with the scaling $\meta\propto\Rs^{-1/2}$ at fixed $w$
expected when the dilaton channel dominates, and the smallest $w/v$ 
moves from $w/v\simeq8$ to $w/v\simeq9$ (Figure~\ref{fig:branches}(b)). In what follows we always use the
Sommerfeld-corrected relic abundance.

\subsection{Analytic structure of the relic surface\label{sec:closed}}

Figure~\ref{fig:branches} displays the behavior of the relic density as a function of the DM mass for a fixed singlet VEV $w$. 
The cross section is
\begin{equation}
    \sigma v_{\rm rel}(H_iH_i\to ss,N_jN_j)=\frac{\lSe^2}{64\pi\meta^2 } \left[ 1+\frac32 \frac{m_N^2}{m_{H^0}^2}(1-\frac{m_N^2}{m_{H^0}^2})^{3/2} \right].
\end{equation}
In the instantaneous freeze-out
approximation~\cite{Hambye:2009pw} ($x_f\simeq24$, $g_*=110$) obtaining the correct relic density $\Omega h^2=0.120$ requires
$\langle\sigma_{\rm eff}v_{\rm rel}\rangle=\sigma_0\simeq1.8\times10^{-9}$\,GeV$^{-2}$, which reproduces the numerical results of micrOMEGAs to within 14\% (lower) and 8\% (upper branch) in $\Omega$.

On the upper branch the dilaton channel dominates. Because the symmetry breaking and relic density are determined by the same DM couplings, we have 
the scaling $m_s\propto w^3$, $\meta\propto m_s^{2/3}$.

On the lower branch the relic density is dominated by annihilation via the SM-like Higgs boson. With $\lambda_5\simeq0$, $\meta \propto|\ln R|^{-1/3}$
independently of $w$ at tree level. Toward the Gildener--Weinberg limit the portal couplings vanish and the lower branch tends
to the pure-gauge inert doublet~\cite{Biondini:2017ufr}.

\begin{figure}[t]
\centering
\includegraphics[width=\textwidth]{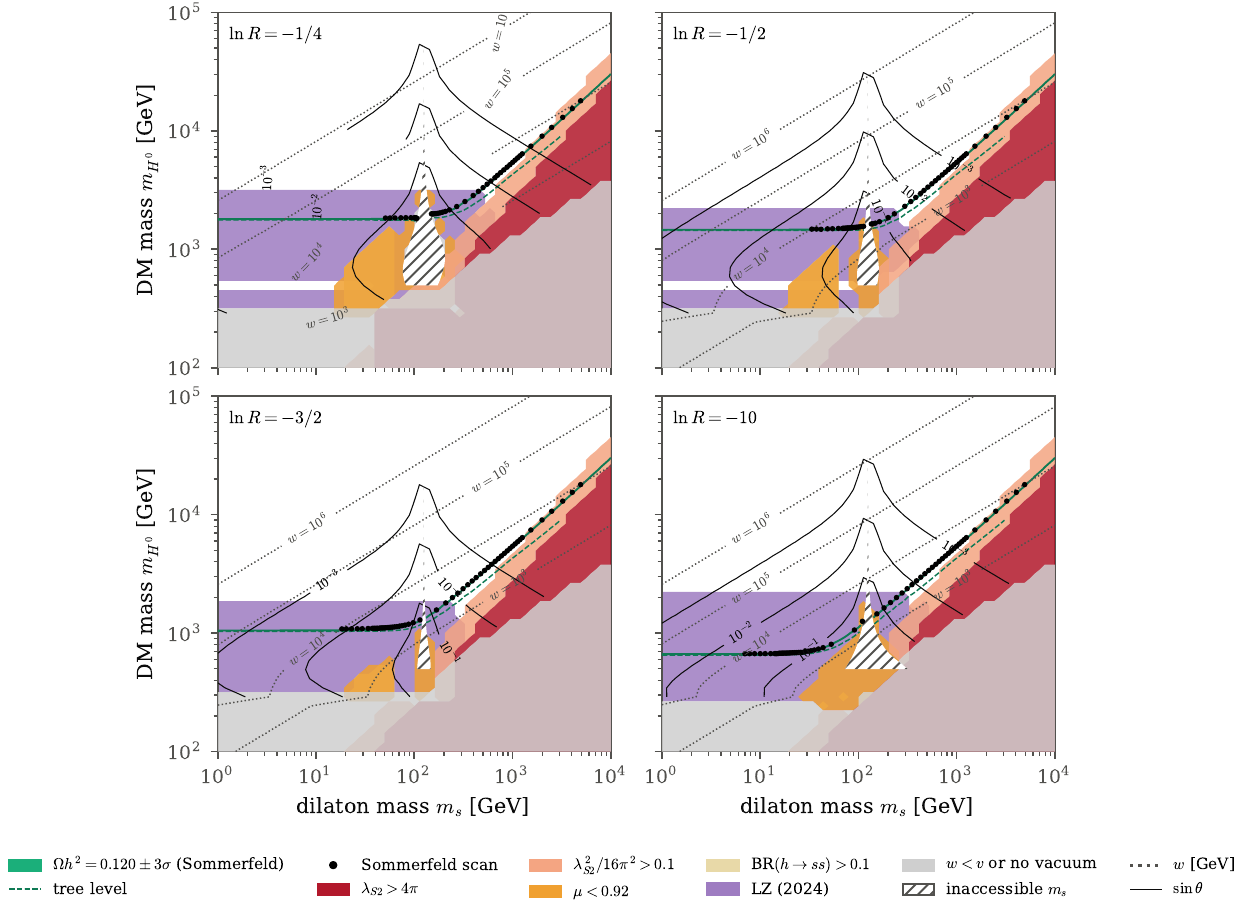}
\caption{Overview of the constraints in the $(m_s,\meta)$ plane at fixed $\ln R$, for $r_{NH}=0.55$ and an $A^0$--$H^0$
mass splitting of 0.2~GeV: Sommerfeld-corrected relic band ($\Omega h^2=0.120\pm3\sigma$, with the tree-level band dashed),
perturbativity, Higgs signal strength, $h\to ss$ and LZ (2024), the last with $\sigma_{\rm SI}$ rescaled by the
Sommerfeld-corrected abundance. Dotted and thin solid lines: contours of $w$ and $\sin\theta$. Black dots: points of the Sommerfeld scan.}
\label{fig:overview}
\end{figure}

Figure~\ref{fig:overview} shows the relic density in the $(m_s,\meta)$ plane at fixed $\ln R$. The relic density curve behaves similarly to that of singlet DM~\cite{Kannike:2022pva}, being horizontal as a function of 
$\meta$ for light dilatons and rising as $\meta\propto m_s^{2/3}$ for heavy ones. A contour of fixed $w$, $\meta\propto(m_sw)^{1/2}$, crosses it twice. At fixed dilaton mass $m_s$, the
Sommerfeld effect raises the band by only 2\% for $m_s\lesssim10$~GeV, where the relic density is set by the
electroweak channels, by 4--14\% at $m_s\simeq100$~GeV and by 20--40\% for $m_s\simeq1$--3~TeV.

\section{Constraints and the viable region\label{sec:constraints}}

We now apply the collider and direct-detection
constraints, which define the viable region, and then discuss indirect detection, which depends on the
Galactic halo profile.

\subsection{Higgs sector}

Precision measurements at the Large Electron--Positron Collider (LEP) exclude decays of the SM $Z$ and $W^{\pm}$ bosons into invisible particles, requiring~\cite{Gustafsson:2007pc,Cao:2007rm} $m_{H^\pm} + m_{H^0,A^0} > m_W$ and $m_{H^0} + m_{A^0}, 2 m_{H^\pm} > m_Z$. The searches for charginos and neutralinos give two additional indirect bounds: $m_{H^\pm} > 70$--$90$~GeV~\cite{Pierce:2007ut} and exclusion of masses in the region~\cite{Lundstrom:2008ai}
\begin{equation}
  m_{H^0} < 80~\text{GeV} ~\land~ m_{A^0} < 100~\text{GeV} ~\land~ m_{A^0} - m_{H^0} > 8~\text{GeV}.
\end{equation}

The Higgs and the dilaton mix through $\lambda_{S1}$, and all couplings of the SM-like state are rescaled
by $\cos\theta$, so that the signal strength $\mu\simeq\cos^2\theta\,(1-\mathrm{BR}_{h\to ss})$. The global signal strength is
measured as $\mu=1.05\pm0.06$ by ATLAS~\cite{ATLAS:2022vkf} and $\mu=1.002\pm0.057$ by
CMS~\cite{CMS:2022dwd}. We require $\mu>0.92$, close to the lower $2\sigma$ bounds of both. Among the points with correct relic density, 
the mixing reaches $\theta\simeq0.26$ on the lower branch and $0.23$ on the upper branch, so most of the points are unaffected. We also tested the points with HiggsTools~\cite{Bahl:2022igd}, which gives practically the same results as this simple condition.

Electroweak precision observables constrain the inert doublet through the oblique parameters $S$ and
$T$~\cite{Peskin:1991sw,Barbieri:2006dq}. In particular, the $T$ parameter, which measures the custodial-symmetry breaking by the mass splittings among
$H^0$, $A^0$ and $H^\pm$, is given by
\begin{align}
T&=\frac{1}{16\pi^2\alpha v^2}\Big[F(m_{H^\pm},m_{H^0})+F(m_{H^\pm},m_{A^0})-F(m_{A^0},m_{H^0})\Big],\nonumber\\
F(x,y)&=\frac{x^2+y^2}{2}-\frac{x^2y^2}{x^2-y^2}\ln\frac{x^2}{y^2},
\end{align}
which can be approximated as $F(x,y)\simeq\frac23(x-y)^2$ for $|x-y|\ll x$. In our parameter space the inert states are heavy and nearly
degenerate: $m_{A^0}-m_{H^0}\leq0.5$~GeV and $m_{H^\pm}-m_{H^0}\lesssim7$~GeV on the lower branch and $\lesssim3$~GeV
on the upper branch, so that $T\lesssim8\times10^{-4}$ and $|S|\lesssim3\times10^{-4}$ for all perturbatively reliable
viable points. The dilaton--Higgs mixing adds $\Delta T\simeq-\frac{3}{16\pi c_W^2}\sin^2\theta\ln(m_s^2/m_h^2)$ and
$\Delta S\simeq\frac{1}{12\pi}\sin^2\theta\ln(m_s^2/m_h^2)$, with at most $|\Delta T|\simeq1.5\times10^{-3}$ and
$|\Delta S|\simeq5\times10^{-4}$. Both are two orders of magnitude below the current precision,
$S=-0.04\pm0.10$, $T=0.01\pm0.12$~\cite{ParticleDataGroup:2024cfk}, so electroweak precision data do not
constrain the model.

\subsection{Direct detection and the DM--Higgs coupling\label{sec:dd}}

The spin-independent cross section, in the limit $m_{H^0} \gg m_\mathcal{N}$, follows from the exact tree-level amplitude with both scalar
mediators,
\begin{equation}
\sigma_{\rm SI} = \frac{f_N^2 m_{\mathcal N}^4}{4\pi\meta^2}\Big[2\lambda_L\Big(\frac{c_\theta^2}{m_{h_1}^2}+\frac{s_\theta^2}{m_{h_2}^2}\Big)
+ \lSe\frac{w}{v}\,c_\theta s_\theta\Big(\frac{1}{m_{h_1}^2}-\frac{1}{m_{h_2}^2}\Big)\Big]^2 ,
\end{equation}
with $m_{\mathcal N}$ the nucleon mass, $f_N=0.30$~\cite{Cline:2013gha}, $c_\theta=\cos\theta$, $s_\theta=\sin\theta$, and $m_{h_1}$, $m_{h_2}$ the masses of the
Higgs-like and dilaton-like states. For small mixing it reduces to
\begin{equation}
\sigma_{\rm SI}\simeq\frac{f_N^2m_{\mathcal N}^4}{4\pi\meta^2}\left[\frac{2\lambda_L}{m_h^2}+\frac{\lSe}{m_s^2}\,\frac{m_{hh}^2}{m_h^2}\,\frac{1+\ln R}{\ln R}\right]^2.
\label{eq:sigSI}
\end{equation}
 The two terms can cancel, yielding a \emph{blind spot}, only if $\lambda_L$
and $(1+\ln R)/\ln R$ have opposite signs. For $\lambda_L>0$,
the blind spot exists only for $-1<\ln R<0$, i.e.\ near the multi-phase critical
point, while for $\lambda_L<0$ it exists only for $\ln R<-1$. At $\lambda_4=-\lambda_5$, i.e.\ $\lambda_L=\lambda_3/2$, and for $r_{NH}\to0$, Eq.~\eqref{eq:sigSI} gives
$\sigma_{\rm SI}=4\pi^3f_N^2m_{\mathcal N}^4/\meta^6$, the analog of Eq.~(27) of Ref.~\cite{Kannike:2022pva}. We compare with the LZ (2024) limit~\cite{LZ:2024zvo}.
As a consequence of the blind-spot condition, the lower branch survives the LZ bound only for $-1<\ln R<0$. The upper branch lies below the LZ bound at
all $\ln R$.

\begin{figure}[t]
\centering
\includegraphics[width=0.75\textwidth]{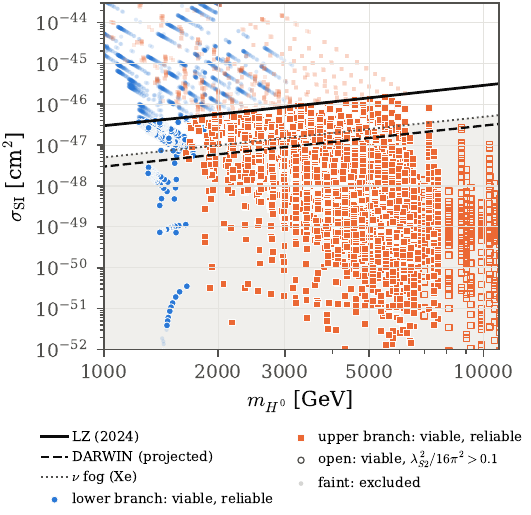}
\caption{Spin-independent cross section of the relic points. Filled markers: viable and
perturbatively reliable. Open markers: viable with $\lSe^2/16\pi^2>0.1$. Faint markers: excluded by LZ (2024) or by the
Higgs signal strength. Solid line: LZ (2024)~\cite{LZ:2024zvo}. Dashed line: DARWIN projection~\cite{DARWIN:2016hyl}. Dotted line
and shading: xenon neutrino fog~\cite{OHare:2021utq}.}
\label{fig:dd}
\end{figure}

\subsection{Viable region\label{sec:viable}}

The lower branch has $\meta\simeq1.2$--$2.5$~TeV, 90\% of it between 1.3 and
1.7~TeV, and, for the positive $\lambda_L\simeq\lambda_3/8$ of our scan, exists only for $-1<\ln R<0$. The upper branch extends over all $\ln R$ down to $-10$, with
$\meta\simeq2$--$7$~TeV, $w/v=9$--$22$ and dilaton masses between about 100~GeV and 2~TeV. Figure~\ref{fig:dd}
shows that about three quarters of the lower branch and a fifth of the upper branch lie within the projected
DARWIN sensitivity~\cite{DARWIN:2016hyl}, above the xenon neutrino fog~\cite{OHare:2021utq}.

\subsection{Indirect detection\label{sec:ID}}

The tree-level annihilation cross section today, computed with micrOMEGAs for $v\to0$, is
$\sigma v\simeq5\times10^{-26}$~cm$^3$\,s$^{-1}$ on the lower branch, dominated by $W^+W^-$, and
$(2$--$4)\times10^{-26}$~cm$^3$\,s$^{-1}$ on the upper branch, dominated by $ss$ and $N_iN_i$. The values differ from the
canonical thermal value because coannihilations dilute the effective cross section at freeze-out, while
the Sommerfeld effect at freeze-out lowers the tree-level cross section required for the relic abundance. The
dilatons decay as a heavy SM-like scalar ($WW$, $ZZ$, $hh$, $t\bar t$), and the right-handed neutrinos to $\ell W$,
$\nu Z$ and $\nu h$ in the ratio $2:1:1$. We obtain the photon spectra of these cascades with micrOMEGAs, giving
the dilaton its Higgs couplings rescaled by $\sin\theta$ and the $N_i$ a small mixing with the active
neutrinos.

We evaluate the Sommerfeld factor today, $\Ss$, at $v_{\rm rel}=10^{-3}$, where only the $H^0H^0$ channel is
open and the enhancement is saturated. On the lower branch $\Ss\simeq2.3$. On the upper branch $\Ss$ grows with
the mass, from a median of 15 at 2--3~TeV to $\sim$200 at 4--6~TeV, with resonances. We cap $\Ss$ at
$6\times10^4$ to avoid unphysically large values, below the $s$-wave unitarity bound for all points. The computed signals are compared with the H.E.S.S.\ Inner Galaxy Survey limits on the continuum
(546~h, Einasto and NFW profiles)~\cite{HESS:2022ygk} and on $\gamma$-ray lines~\cite{HESS:2026ila}, and with the
CTA projection~\cite{CTA:2020qlo}. The cascades are recast to a $W^+W^-$-equivalent cross section through
their photon yield above 0.1--0.3~TeV. The line cross section,
$\sigma v_{\gamma\gamma}+\frac12\sigma v_{Z\gamma}$, is generated by the $H^+H^-$ component of the wave function.

\begin{figure}[t]
\centering
\includegraphics[width=\textwidth]{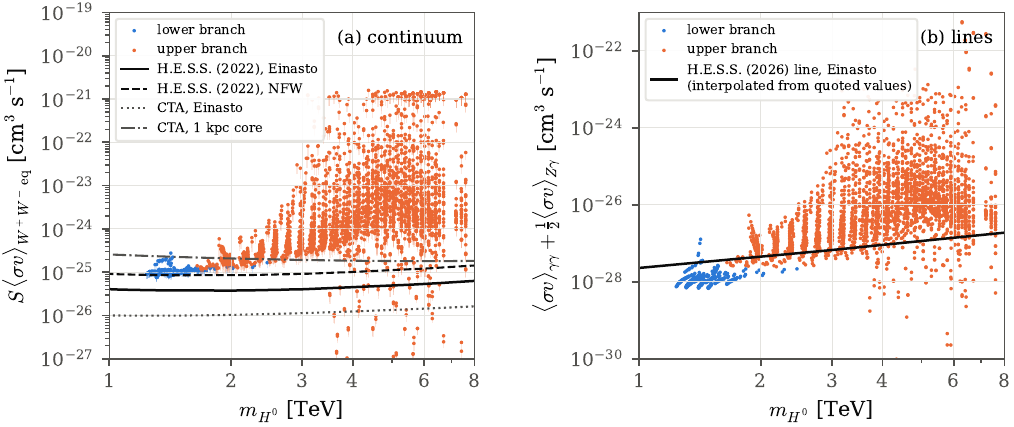}
\caption{Indirect detection of the perturbatively reliable viable points, with the Sommerfeld factor.
(a) Continuum: $W^+W^-$-equivalent cross section (dots for the photon yield above 0.1~TeV, lines down to 0.3~TeV),
against the H.E.S.S.\ Inner Galaxy Survey limits~\cite{HESS:2022ygk} for Einasto and NFW profiles and the
CTA projection~\cite{CTA:2020qlo} for Einasto and a 1~kpc core. (b) $\gamma$-ray lines, against the H.E.S.S.\
line limit~\cite{HESS:2026ila} (Einasto, interpolated through the values quoted there).}
\label{fig:id}
\end{figure}

The result is shown in Figure~\ref{fig:id}. The lower branch is excluded by the continuum limit for the Einasto
profile, and for 52--92\% of the points, depending on the recast, also for NFW. On the upper branch the continuum excludes 97\% of the reliable points for both
profiles, and the line search 91\%. The 3\% of points that survive lie in Sommerfeld minima produced by
destructive interference between the channels ($\Ss=0.05$--5, with about half of them at $\Ss < 0.5$), at
$\meta=3.5$--7.4~TeV and over the whole range of $\ln R$. Our conclusions agree with the results of Refs.~\cite{Garcia-Cely:2015khw,Justino:2024etz} for the inert doublet model, which is excluded by H.E.S.S.\ for the Einasto profile in the whole range of 1--8~TeV~\cite{Justino:2024etz}. In our case, the dilaton strengthens the enhancement further. A cored
Galactic halo, which weakens the H.E.S.S.\ limits by up to two orders of magnitude~\cite{HESS:2022ygk,Justino:2024etz},
is therefore required. In the future, most of the parameter space will be tested by CTA (Figure~\ref{fig:id}(a)). Because the halo profile is uncertain, we do
not use indirect detection to restrict the viable region. The CTA reach is discussed in more detail in Sec.~\ref{sec:compl}.

\subsection{Perturbativity and the Landau pole}

\begin{figure}[t]
\centering
\includegraphics[width=0.55\textwidth]{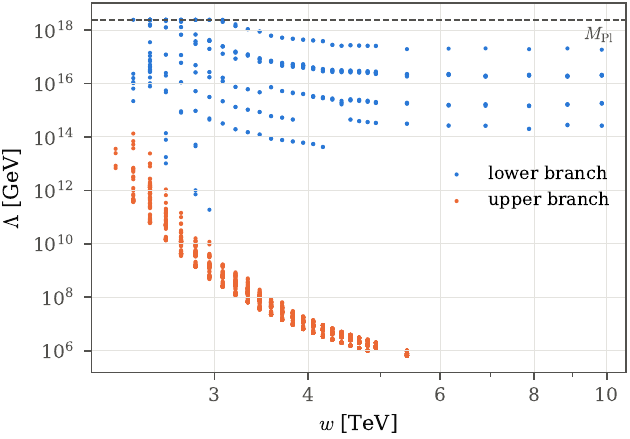}
\caption{Scale $\Lambda$ at which the first coupling reaches its perturbativity limit, for the perturbatively
reliable viable points, against the dilaton VEV. Dashed line: Planck mass.}
\label{fig:landau}
\end{figure}

We call a point \emph{perturbatively reliable} when $\lSe^2/(16\pi^2)<0.1$. At $\lSe\simeq4$ this
corresponds to an 8\% two-loop correction to $\beta_{\lambda_S}$. To assess the range of validity of the
model we also compute the Landau pole $\Lambda$ at which the first coupling
crosses its perturbativity limit ($4\pi$ for quartics, $\sqrt{4\pi}$ for gauge and Yukawa couplings) when run
up from $\mu_0$ with the one-loop RG equations. On the lower branch $\Lambda\simeq10^{14}$--$10^{18}$~GeV, and a few points remain perturbative up to the Planck scale.
On the upper branch $\Lambda\simeq10^{6}$--$10^{14}$~GeV, far below the Planck scale
(Figure~\ref{fig:landau}). Keeping the dominant terms,
$16\pi^2\,d\lSe/d\ln\mu\simeq4\lSe^2+6 \lSe Y_S^2$, gives
\begin{equation}
\ln\frac{\Lambda}{\mu_0}\simeq\frac{16\pi^2}{6Y_S^2}\,\ln\!\left[\frac{4\pi}{16\pi+6Y_S^2}\,\frac{4\lSe+6Y_S^2}{\lSe}\right],
\end{equation}
which reproduces the numerical $\ln(\Lambda/\mu_0)$ to about 20\%. Our reliability criterion corresponds
to $\Lambda/w\gtrsim10^2$. Unlike the singlet case of Ref.~\cite{Kannike:2022pva}, where light dilatons
allow perturbativity up to the Planck scale, the upper branch requires new physics, or a
non-perturbative completion, well below it.

\section{The phase transition\label{sec:PT}}

In the early Universe, the temperature was so high that the shape of the thermal scalar potential was completely different from the current one. The scalars, situated at the origin of field space at high temperature, underwent a phase transition to our electroweak minimum as the Universe cooled.

\subsection{Effective potential at finite temperature\label{sec:Veff}}

We work on the background $H_1\to(0,h)/\sqrt2$, $H_2\to0$ and $S$, on which the tree-level potential is given by Eq.~\eqref{eq:V:0:bkgrnd}.
The one-loop Coleman--Weinberg potential at a fixed renormalization scale $Q$ is
\begin{equation}
V=V_0+V_1(Q)+V_T,
\end{equation}
where the thermal part of the potential is given by
\begin{equation}
    V_T=\frac{T^4}{2\pi^2}\Big[\sum_bn_b\,J_B\Big(\frac{m_b^2}{T^2}\Big)+\sum_fn_f\,J_F\Big(\frac{m_f^2}{T^2}\Big)\Big],
\end{equation}
with the thermal functions
\begin{equation}
    J_{B,F}(y^2)=\pm\int_0^\infty dx\,x^2\ln\big(1\mp e^{-\sqrt{x^2+y^2}}\big),
\end{equation}
and $m_b$ and $m_f$ are the field-dependent masses, $c_b=3/2$ for scalars and longitudinal gauge modes and $1/2$ for transverse ones, which reproduces $c_b=5/6$ for each vector boson at zero temperature. Daisy resummation
follows the Parwani prescription~\cite{Parwani:1991gq}: the Debye-corrected masses (Appendix~\ref{app:veff}) replace the field-dependent masses in
both $V_1$ and $V_T$, for all bosonic modes except the transverse gauge modes.

The transition from the origin proceeds in two steps: first along $h=0$, after which the Higgs rolls to the electroweak minimum. Since $V$ is even
in $h$, the $h=0$ bounce is an exact solution of the two-field equations. 
The thermal barrier is generated by the inert doublet and the right-handed neutrinos. 

\subsection{RG-improved alternatives}

As in Refs.~\cite{Kierkla:2022odc,Arteaga:2024vde}, we also consider RG-improved potentials, in which the couplings run at
one loop from $\lambda_S=\lHS=0$ at $\mu_0$ and $V=V_0(\lambda_i(\mu))+V_T$, with $V_1$
omitted because its leading logarithms are already resummed. We use two scale choices, $\mu^2=S^2+v^2$
(scheme A) and $\mu^2=S^2+(\pi T)^2+(1\,{\rm GeV})^2$ (scheme B). The scale $\mu$ is taken to be independent of the field $h$, since
otherwise the running of $\lambda_S$ induces a spurious positive $h$ curvature. Scheme A follows the
field-dependent scale of Ref.~\cite{Kierkla:2022odc}, while scheme B also tracks the temperature, similarly to the running coupling $\lambda_S(T)$ that controls the supercooled transition in Ref.~\cite{Arteaga:2024vde}. We refer
to the fixed-scale baseline, whose scale is set by the symmetry breaking, as scheme C.

To see the effect of the renormalization scale, we also vary $Q\to2Q,\,Q/2$, shifting
\begin{equation}
\delta\lambda_S=\frac{\ln(Q'^2/Q^2)}{16\pi^2}\,\big(\lSe^2-6Y_S^4\big),\qquad
\delta\lHS=\frac{\ln(Q'^2/Q^2)}{16\pi^2}\,\lSe(2\lambda_3+\lambda_4),
\end{equation}
which keeps the zero-temperature potential fixed at one loop. The spread between treatments of the effective potential dominates the theoretical uncertainty, as in other supercooled models~\cite{Croon:2020cgk,Kierkla:2023von}. Varying the scale by a factor of two barely changes it.

In both RG-improved schemes the QCD trigger
fails for part of the never-tunneling points, because the running portal is not negative at the relevant
scale (Sec.~\ref{sec:qcd}). As seen from Figure~\ref{fig:schemes}, in the $(\alpha_\theta,\beta/H)$ plane, scheme B and the baseline C lie on one
common curve, while scheme A falls below it at large $\alpha_\theta$.\footnote{The natural next step would be a
next-to-leading-order treatment in the dimensionally reduced theory~\cite{Kierkla:2023von}. In a classically conformal model it changed the percolation temperature by up to a factor of two
and the bubble size by up to 50\%~\cite{Kierkla:2023von}.}

\subsection{Nucleation, percolation and completion}

The three-dimensional bounce action $S_3(T)$ is computed with CosmoTransitions~\cite{Wainwright:2011kj}
on the spline of $V(S,T)$, down to $T=20$~MeV, below the temperature at which the QCD condensate can
trigger the transition (Sec.~\ref{sec:qcd}).%
\footnote{We cross-checked a few points with PhaseTracer~\cite{Athron:2020sbe} and BSMPT~\cite{Basler:2018cwe}, with essentially the same results.}
The nucleation rate is given by
$\Gamma=T^4(S_3/2\pi T)^{3/2}e^{-S_3/T}$~\cite{Linde:1981zj}, and the Hubble rate includes the vacuum energy,
$H^2=(\rho_{\rm rad}+\Delta V_0)/3M_{\rm Pl}^2$ with $\rho_{\rm rad}=\pi^2g_*T^4/30$ and $g_*=117$ (the SM,
$H_2$, $S$ and three $N_i$). The nucleation temperature is obtained by solving
\begin{equation}
    \int_{T_n}^{T_c}\frac{dT}{T}\,\frac{\Gamma}{H^4}=1. 
\end{equation}
The percolation temperature is given by $I(T_p)=0.34$, where
\begin{equation}
I(T)=\frac{4\pi}{3}\int_T^{T_c}dT'\frac{\Gamma(T')}{T'^4H(T')}\Big[\int_T^{T'}\frac{dT''}{H(T'')}\Big]^3
\end{equation}
is the expected volume of true-vacuum bubbles per unit volume, so that the false-vacuum fraction is
$e^{-I}$, evaluated with $v_w=1$. We say that the transition \emph{completes} when $T_p$ exists and the physical false-vacuum volume
decreases, $3+T\,dI/dT|_{T_p}<0$~\cite{Ellis:2018mja,Kierkla:2022odc,Athron:2023xlk}. The
transition parameters, the inverse time duration $\beta/H=T\,d(S_3/T)/dT$, the trace-anomaly strength~\cite{Giese:2020rtr}
$\alpha_\theta=[\Delta V-\frac{T}{4}\partial_T\Delta V]/\rho_{\rm rad}$, and the reheating temperature
$T_*=T_p(1+\alpha_\theta)^{1/4}$, are evaluated at $T_p$. The action $S_3/T$ is fitted by a smoothing spline in $(\ln T,\ln S_3/T)$ on 20
temperatures between $0.95\,T_c$ and 20~MeV, refined near $S_3/T=4\ln(T/H)$. A point that percolates below the
QCD trigger temperature $T_{\rm trig}$ of Sec.~\ref{sec:qcd} is counted as QCD-triggered.
\subsection{Outcomes of the phase transition}

\begin{figure}[t]
\centering
\includegraphics[width=\textwidth]{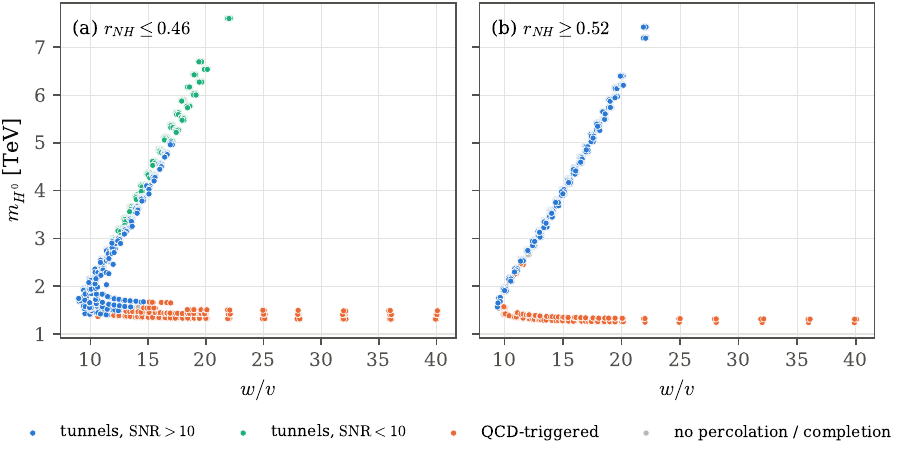}
\caption{Outcome of the dilaton transition in the baseline scheme for the perturbatively reliable
points, in the plane of $w/v$ and the DM mass, for (a) $r_{NH}\leq0.46$ and (b) $r_{NH}\geq0.52$. Blue: the
transition tunnels and completes with a LISA signal-to-noise ratio ${\rm SNR}>10$. Green: it tunnels and completes with
${\rm SNR}<10$. Orange: it is triggered by the QCD condensate before it can tunnel. Gray: it nucleates but
does not percolate or complete.}
\label{fig:outcome}
\end{figure}

Figure~\ref{fig:outcome} shows the outcome of the transition over the parameter space in the baseline scheme. On
the upper branch the field tunnels and completes the transition everywhere. On most of the lower branch, at
$w/v\gtrsim12$, the dilaton is too light for tunneling to occur before the QCD era, and the transition is
triggered by the quark condensate (Sec.~\ref{sec:qcd}). Most of the reliable points tunnel, with about 12\% QCD-triggered, and a tiny percentage nucleate but do not percolate or
complete. 

The transitions are strongly supercooled, and their strength grows with $r_{NH}$, i.e.\ with
$m_N/\meta$. At $r_{NH} =0.01$ typically $\alpha_\theta\simeq0.1$, at $r_{NH} =0.3$ we have $\alpha_\theta\simeq1$, and for
$r_{NH} \gtrsim0.6$ the supercooling becomes extreme, with $\alpha_\theta\gg1$. At every $r_{NH}$ some points
tunnel only deep in the vacuum-dominated era, at $T_p$ between 40~MeV and 1~GeV, just before the QCD
trigger, and these have $\alpha_\theta$ up to $10^{14}$.

\begin{figure}[t]
\centering
\includegraphics[width=0.6\textwidth]{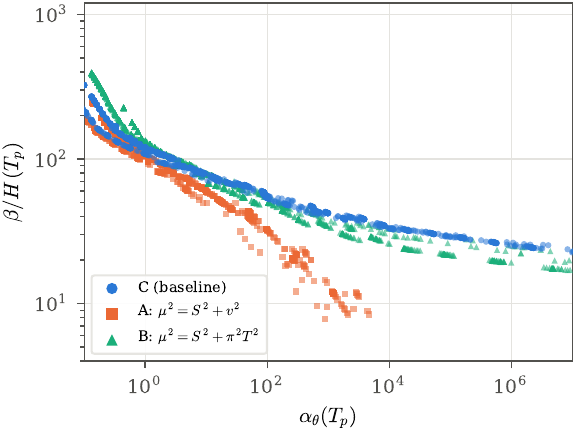}
\caption{$\beta/H$ against $\alpha_\theta$ at the percolation temperature for the completing,
perturbatively reliable points, in the fixed-scale baseline C (blue circles) and in the RG-improved schemes
A ($\mu^2=S^2+v^2$, orange squares) and B ($\mu^2=S^2+\pi^2T^2$, green triangles). Schemes B and C follow one common curve, while scheme A falls below it at
large $\alpha_\theta$.}
\label{fig:schemes}
\end{figure}

Figure~\ref{fig:schemes} shows how the parameters of the transition depend on the scheme: the temperature-dependent scheme B agrees well with the baseline scheme C.

Strongly supercooled transitions can produce primordial black holes
from the delayed decay of false-vacuum patches if $\beta/H\lesssim6$--7~\cite{Gouttenoire:2023naa,Lewicki:2024ghw}. With the collapse probability of
Ref.~\cite{Gouttenoire:2023naa} this gives $f_{\rm PBH}<10^{-19}$, and the more optimistic fit of
Ref.~\cite{Lewicki:2024ghw} gives $f_{\rm PBH}<10^{-6}$, for masses $2\times10^{-8}$--$6\times10^{-7}\,M_\odot$.
Both are far below the microlensing limits, and a gauge-invariant treatment of the curvature perturbation
suggests that both estimates are too large~\cite{Franciolini:2025ztf}. Black-hole formation is therefore negligible.

\subsection{Points that do not tunnel: the QCD trigger\label{sec:qcd}}

For about 12\% of the reliable points (orange in Figure~\ref{fig:outcome}), $S_3/T$ does not drop
below the nucleation threshold before the QCD condensate forms. Scale invariance forbids a tadpole for $S$, so the QCD
condensate reaches the dilaton only through the $h^2S^2$ coupling: the condensate of six massless
flavors, dominated by the top, induces a Higgs VEV~\cite{Witten:1980ez,Iso:2017uuu,vonHarling:2017yew},
\begin{equation}
\Pi_h\,h+\lambda_1h^3=\frac{\sum_qm_q}{v}\,\Lambda_\chi^3 ,\qquad h=\langle h\rangle_{\rm QCD},
\end{equation}
and the false vacuum becomes unstable when
\begin{equation}
m_s^2(0)=\frac{\lHS}{2}h^2+\frac{6Y_S^2T^2}{\pi^2}J_F'(0)
+\sum_in_i\kappa_i\Big[\frac{m_i^2}{32\pi^2}\Big(\ln\frac{m_i^2}{Q^2}-1\Big)+\frac{T^2}{2\pi^2}J_B'\Big(\frac{m_i^2}{T^2}\Big)\Big]<0 .
\end{equation}
The sum runs over the inert states, with $\kappa_i=\lSe$ and $m_i^2=\Pi_2+c_ih^2/2$, and over the Higgs
doublet, with $\kappa_i=\lHS$ and $m_i^2=\Pi_h+\lambda_1h^2$ (three Goldstones) or $\Pi_h+3\lambda_1h^2$.
Here $J'(y)=\int_0^\infty dx\,x^2/[2E(e^E\mp1)]$ with $E=\sqrt{x^2+y}$, and $J_F'(0)=\pi^2/24$.

\begin{figure}[t]
\centering
\includegraphics[width=0.6\textwidth]{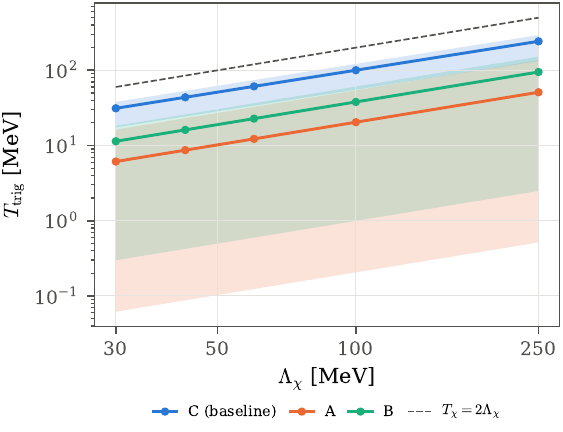}
\caption{QCD-triggered transition. Trigger temperature against the condensate scale $\Lambda_\chi$ for
the never-tunneling reliable points in the three schemes: median (line) and full range (band). Dashed line:
the temperature $T_\chi=2\Lambda_\chi$ below which the condensate is switched on.}
\label{fig:qcd}
\end{figure}

The condensate $\Lambda_\chi^3=|\langle\bar qq\rangle|$ is switched on below $T_\chi=2\Lambda_\chi$, following
the two-flavor ratio $\langle\bar qq\rangle^{1/3}/T_n^{\rm QCD}\simeq0.5$ (see Ref.~\cite{Iso:2017uuu}).
With $\Lambda_\chi=42.5$~MeV we
reproduce the six-flavor transition temperature $\simeq85$~MeV, and we scan $\Lambda_\chi=30$--$250$~MeV. The
instability sets in for every never-tunneling point of the baseline, at $T_{\rm trig}\simeq\Lambda_\chi$
($T_{\rm trig}=24$--53~MeV for $\Lambda_\chi=42.5$~MeV), after $\ln(T_V/T_{\rm trig})\simeq7.6$--8.7 e-folds of
vacuum-dominated expansion (6--9 over the range of $\Lambda_\chi$, see Figure~\ref{fig:qcd}). Reheating restores $T\simeq T_V$ in all cases,
so nucleosynthesis is unaffected. The roll-over leaves no observable gravitational-wave signal (Sec.~\ref{sec:gwqcd}).

\subsection{Reheating and dark matter\label{sec:reheat}}

In all cases $\meta/T_*$ stays below the freeze-out value $x_f\simeq24$, so the inert states
rethermalize after the transition: we are
not in the supercooled DM regime~\cite{Hambye:2018qjv}. The QCD-triggered points are vacuum-dominated when they
roll, and reheat to $T_{\rm RH}\simeq T_V\simeq100$--$145$~GeV, where $\rho_{\rm rad}(T_V)=\Delta V_0$, i.e.
\begin{equation}
T_V=\meta\left[\frac{30(1- r_{NH})}{32\pi^4g_*}\right]^{1/4},
\end{equation}
independent of $w$.

\section{Bubble walls\label{sec:walls}}

Along $h=0$ only $H_2$ and the $N_i$ gain mass across the wall, since they are massless in the symmetric phase. The next-to-leading-order pressure proportional to $\gamma$~\cite{Bodeker:2017cim} is therefore absent, and the wall runs away if $\Delta V(T_p)$ exceeds the B\"odeker--Moore pressure~\cite{Bodeker:2009qy}
\begin{equation}
P_{\rm LO} = \frac{T_p^2}{24}\Big[\sum_b g_b\Delta m_b^2 + \tfrac12\sum_f g_f\Delta m_f^2\Big],
\label{eq:PLO}
\end{equation}
where $g_i$ are the thermal degrees of freedom, evaluated with the zero-temperature masses in the two phases. We also define the ratio
$\alpha_\infty=P_{\rm LO}/\rho_{\rm rad}(T_p)$~\cite{Ellis:2019oqb}. Runaway walls dominate at large $r_{NH}$
and among the extremely supercooled points. Since only
$H_2$ and the $N_i$ contribute, and $\Delta V(T_p)\simeq\Delta V_0$
for supercooled transitions, the runaway criterion takes the closed form
\begin{equation}
\frac{T_p}{\meta}<\sqrt{\frac{3(1-r_{NH})}{4\pi^2\big(4+3\sqrt{2r_{NH}/3}\big)}}.
\end{equation}

For the other points we solve the wall equations with WallGo~\cite{Ekstedt:2024fyq}, with the two species out of
equilibrium.
The collision terms use the full $2\to2$ matrix elements, generated with WallGoMatrix and not truncated
at leading logarithm, because the $\lSe^2$ contact terms dominate. The $s$-channel propagators are
regulated as $(s-m^2)\to s$.

\begin{figure}[t]
\centering
\includegraphics[width=\textwidth]{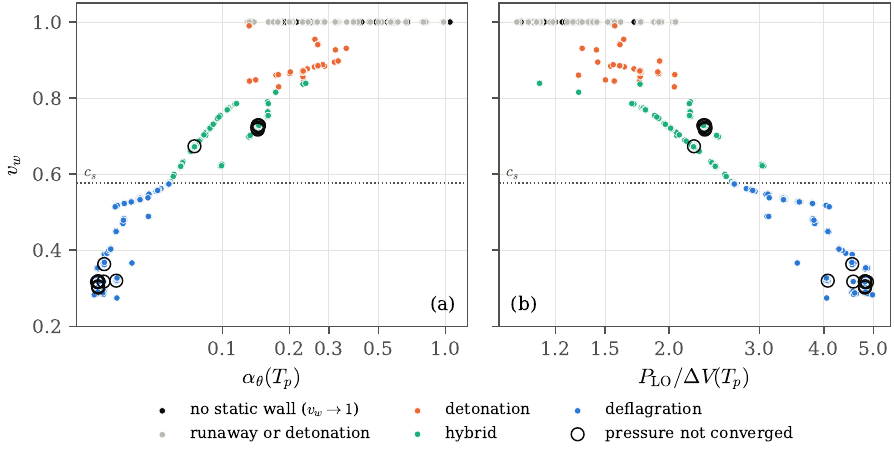}
\caption{Bubble-wall velocities from WallGo for the completing, perturbatively reliable points whose
walls do not run away at leading order, in the baseline scheme,
against (a) the transition strength and (b) the ratio of the leading-order friction to the driving pressure.
Points at $v_w=1$ have no static wall solution below the Jouguet velocity. For gray points the detonation
search is inconclusive. Circles: net pressure not converged to the requested tolerance. Dotted line: speed of sound.}
\label{fig:walls}
\end{figure}

Figure~\ref{fig:walls} shows the results of WallGo for the non-runaway reliable points. For the
stronger transitions no static wall solution exists below the Jouguet velocity: in about 25\% of the cases WallGo finds that the
net pressure stays negative up to $v_J$ and no detonation exists ($v_w\to1$), and in about 15\% the detonation search
is inconclusive. These walls do not run away, since $P_{\rm LO}>\Delta V$ for all of them: they reach a large but
finite Lorentz factor and the energy goes into the plasma.

\section{Gravitational waves\label{sec:GW}}

\subsection{Spectra}

When the wall does not run away, the energy is transferred to the plasma and the signal is dominated by
sound waves. We use the template of Ref.~\cite{Caprini:2019egz},
\begin{equation}
h^2\Omega_{\rm sw}=1.95\times10^{-7}\,(R_*H_*)\,\Upsilon K^2\Big(\frac{100}{g_*}\Big)^{1/3}S\Big(\frac{f}{f_{\rm sw}}\Big),
\label{eq:sw}
\end{equation}
where
\begin{gather}
K = \kappa\alpha/(1+\alpha),
\quad
S(x) = x^3\Big(\frac{7}{4+3x^2}\Big)^{7/2}, 
\quad
R_*H_* = \frac{(8\pi)^{1/3}\max(v_w,c_s)}{\beta/H},
\\
\Upsilon =1-\frac{1}{\sqrt{1+2H\tau_{\rm sw}}},
\quad
H\tau_{\rm sw} = \frac{R_*H_*}{\sqrt{3K/4}},\notag
\quad
f_{\rm sw} = \frac{2.6\times10^{-5}\,{\rm Hz}}{R_*H_*}\,\frac{T_*}{100\,{\rm GeV}}\Big(\frac{g_*}{100}\Big)^{1/6},
\end{gather}
where $\Upsilon$ accounts for the finite lifetime of the source~\cite{Guo:2020grp,Ellis:2020awk}. In the baseline case we use the WallGo velocities where a static solution exists, and $v_w=0.95$ for walls
with $v_w\to1$, while in the other schemes we use $v_w=0.95$ throughout
(Sec.~\ref{sec:walls}). The efficiency factor $\kappa(\alpha,v_w)$ is the fit of
Ref.~\cite{Espinosa:2010hh}, with $c_s=1/\sqrt3$,
\begin{gather}
v_J=\frac{\sqrt{\frac23\alpha+\alpha^2}+c_s}{1+\alpha},\quad
\kappa_A=\frac{6.9\,v_w^{6/5}\alpha}{1.36-0.037\sqrt\alpha+\alpha},\quad
\kappa_B=\frac{\alpha^{2/5}}{0.017+(0.997+\alpha)^{2/5}},\notag\\
\kappa_C=\frac{\sqrt\alpha}{0.135+\sqrt{0.98+\alpha}},\quad
\kappa_D=\frac{\alpha}{0.73+0.083\sqrt\alpha+\alpha},\quad
\delta\kappa=-0.9\ln\frac{\sqrt\alpha}{1+\sqrt\alpha},
\end{gather}
combined as in Appendix~A of Ref.~\cite{Espinosa:2010hh} for deflagrations, hybrids and detonations
(quoted accuracy 15\% for $10^{-3}<\alpha<10$). All non-runaway points have $\alpha_\theta<2$, within the range of the fit.

When the wall runs away, a fraction $\kappa=1-\alpha_\infty/\alpha$ of the energy stays in the walls and
sources bubble collisions, while the fraction $\alpha_\infty/\alpha$ is transferred to the plasma and
sources sound waves~\cite{Ellis:2019oqb}. We include the latter with the template~\eqref{eq:sw} and
$K=\kappa(\alpha_\infty,v_w\to1)\,\alpha_\infty/(1+\alpha)$, which increases the number of observable points by about 7\%.
For the collisions in strongly supercooled transitions we use the lattice fit of
Ref.~\cite{Lewicki:2022pdb},
\begin{equation}
h^2\Omega_{\rm col}=1.67\times10^{-5}\Big(\frac{100}{g_*}\Big)^{1/3}\Big(\frac{H}{\beta}\Big)^2\Big(\frac{\kappa\alpha}{1+\alpha}\Big)^2
\frac{A(a+b)^c}{\big[b(f/f_p)^{-a/c}+a(f/f_p)^{b/c}\big]^c},
\end{equation}
with the parameters for $T_{rr}\propto R^{-2}$, appropriate when no gauge symmetry is broken: $A=5.93\times10^{-2}$,
$a=1.03$, $b=1.84$, $c=1.45$ and $2\pi f_p/\beta=0.64$. Frequencies are redshifted to today with
$f_{H_*}=1.65\times10^{-5}\,{\rm Hz}\,(T_*/100\,{\rm GeV})(g_*/100)^{1/6}$, the Hubble frequency at the transition, below which the spectrum is
continued as $f^3$, as required by causality.

\subsection{LISA sensitivity}

We use the standard six-link LISA sensitivity~\cite{Robson:2018ifk,Babak:2021mhe}, with arm length
$L=2.5\times10^9$~m and $f_*=c/(2\pi L)$,
\begin{equation}
\begin{aligned}
S_n &= \frac{10}{3L^2}\Big[P_{\rm OMS}+\frac{2(1+\cos^2\frac{f}{f_*})P_{\rm acc}}{(2\pi f)^4}\Big]\Big[1+\frac{6}{10}\frac{f^2}{f_*^2}\Big],\notag\\
P_{\rm OMS} &= (1.5\times10^{-11}\,{\rm m})^2\big[1+(2\,{\rm mHz}/f)^4\big],\notag\\
P_{\rm acc} &= (3\times10^{-15}\,{\rm m\,s^{-2}})^2\big[1+(0.4\,{\rm mHz}/f)^2\big]\big[1+(f/8\,{\rm mHz})^4\big],
\end{aligned}
\end{equation}
and $\Omega_n=4\pi^2f^3S_n/(3H_0^2)$ with $h=0.674$. The signal-to-noise ratio,
\begin{equation}
{\rm SNR}=\Big[T_{\rm obs}\int df\,\Big(\frac{\Omega_{\rm GW}(f)}{\Omega_n(f)}\Big)^2\Big]^{1/2},
\end{equation}
is integrated over
$10^{-5}$--$10^{-1}$~Hz with $T_{\rm obs}=4\,{\rm yr}\times75\%$~\cite{Caprini:2019egz}, and we call a signal
observable for ${\rm SNR}>10$. Our implementation reproduces the six-link power-law sensitivity of
Ref.~\cite{Babak:2021mhe} to 1--4\% when evaluated with their observation time of 4.5~yr. The amplitude prefactor of the sound-wave template differs between
implementations by up to a factor of two, which changes the observable fraction by a few percent.

\subsection{Gravitational-wave signals}

\begin{figure}[t]
\centering
\includegraphics[width=0.6\textwidth]{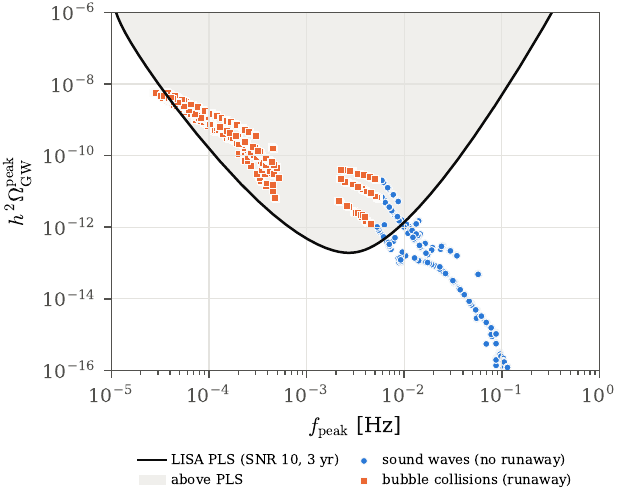}
\caption{Spectral peaks of the gravitational-wave signal of the completing, perturbatively reliable points in the baseline scheme C, by source: sound waves for walls that do not run away, and bubble collisions plus the
sound-wave contribution of the energy transferred to the plasma for runaway walls. Black line: LISA
power-law sensitivity for ${\rm SNR}=10$ and 3~yr of effective observation, computed with the noise model
of Refs.~\cite{Robson:2018ifk,Babak:2021mhe}.}
\label{fig:gw}
\end{figure}

Figure~\ref{fig:gw} shows the
spectral peaks of every completing reliable point in the baseline. The signal follows the strength of the transition: the fraction of tunneling points that
is observable at LISA grows from 26\% at $r_{NH}=0.01$ to 61\% at $r_{NH}=0.3$, 99\% at $r_{NH}=0.55$ and 100\% at
$r_{NH}=0.85$. Overall, 60\% have ${\rm SNR}>10$. Runaway walls
give bubble-collision spectra, which peak at lower frequencies and have the largest SNRs. The computed wall velocities change the sound-wave signal of
individual points by factors of order one (up to an order of magnitude for slow deflagrations), but leave the
set of observable points unchanged, because the observable non-runaway walls have $v_w\to1$ or
$v_w\simeq0.8$--$1$.

\subsection{Points that do not tunnel\label{sec:gwqcd}}

The spinodal roll-over produces no observable gravitational waves. Below $T_{\rm trig}$ the mass at the origin turns tachyonic,
$m_s^2(0)\simeq-|dm_s^2(0)/dT|\,T_{\rm trig}Ht$, and fluctuations grow until the field reaches the true vacuum,
after $N_g=\ln(w/\delta S_0)\simeq10$--40 e-folds of growth from thermal fluctuations $\delta S_0\sim T_{\rm trig}$.
This takes $Ht\lesssim10^{-6}$, and the growth rate at that moment, which sets the inverse size of the
inhomogeneities, is $\beta_{\rm eff}/H\simeq7\times10^7$--$2\times10^9$ over $\Lambda_\chi=30$--250~MeV. Because the vacuum
energy then reheats the Universe to $T_{\rm RH}\simeq T_V$ (Sec.~\ref{sec:reheat}), the signal is redshifted from
the electroweak scale, not from the QCD scale, as in Refs.~\cite{Iso:2017uuu,vonHarling:2017yew}. Treating the
roll-over as a bubble collision with full energy release~\cite{Lewicki:2022pdb}, which overestimates it, the
spectrum peaks at 0.2--3~kHz with $h^2\Omega_{\rm GW}\lesssim2\times10^{-22}$, and stays below $10^{-37}$ in the
nanohertz band. With six massless flavors the chiral transition itself is first order~\cite{Pisarski:1983ms},
but it releases only the energy of the plasma, a fraction $(T_\chi/T_V)^4\sim10^{-13}$ of the total, and its
signal is negligible as well. The gravitational-wave signature of the model therefore comes entirely from the
points that tunnel.

\section{Complementarity of the probes\label{sec:compl}}

\begin{figure}[!htb]
\centering
\includegraphics[width=0.6\textwidth]{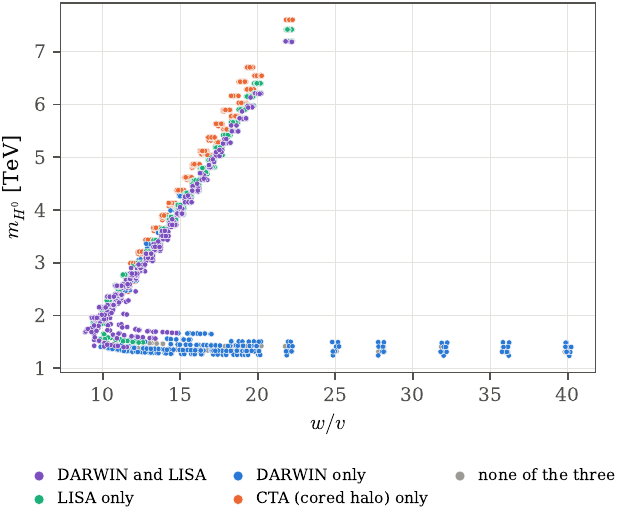}
\caption{Reliable viable points classified by the experiments that reach them: DARWIN (projected direct-detection
sensitivity), LISA (${\rm SNR}>10$, baseline treatment) and CTA (projection for a 1~kpc-cored Einasto halo,
shown only where neither DARWIN nor LISA reaches the point), in the plane of $w/v$ and the DM mass, with a
small horizontal jitter.}
\label{fig:compl}
\end{figure}

The dark-matter and gravitational-wave signatures test different parts of the viable region.
Figure~\ref{fig:compl} classifies the viable points by the experiments that reach
them: the projected DARWIN sensitivity for direct detection~\cite{DARWIN:2016hyl}, LISA with ${\rm SNR}>10$ in the baseline treatment~\cite{Caprini:2019egz}, and
the CTA projection for a Galactic halo with a 1~kpc core~\cite{CTA:2020qlo}, the case left open by H.E.S.S.
The two branches behave in opposite ways. On the lower branch direct detection dominates: DARWIN reaches
75\% of the points, while the transition is mostly triggered by the QCD condensate, so only 18\% are
visible at LISA, and the annihilation signal is too weak for CTA with a core. On the upper branch the
gravitational-wave signal dominates: 66\% of the points are visible at LISA, against 21\% at DARWIN, and CTA
reaches 91\% even with a core. Altogether, at least 95\% of the points are reached by at least one of the three experiments.

\section{Summary and conclusions\label{sec:summary}}

Multi-phase criticality offers a possible explanation of the hierarchy problem. We studied a multi-phase critical model with an inert doublet as the dark matter, a dilaton, and three right-handed neutrinos for the type-I seesaw mechanism. We analyzed the symmetry breaking and the DM phenomenology, together with the cosmological phase transition and its gravitational-wave signal.
The electroweak symmetry is broken by quantum corrections generated by couplings to the inert doublet. Positivity of the dilaton mass forces the right-handed
neutrinos below $0.9\,\meta$.

The coupling to the dilaton changes the behavior of DM compared to the usual IDM. The relic abundance has two solutions, a lighter (1.2--2.5~TeV, lower branch) and a heavier (2--7~TeV, upper branch) DM mass. The lighter DM survives direct detection only at the blind spot near the multi-critical point, whereas the heavier DM evades it altogether. The heavier DM, instead, has a large Sommerfeld enhancement, both at freeze-out and today, which dilaton exchange strengthens further: it is detectable, and constrained, by indirect rather than direct detection.
H.E.S.S.\ observations of the Galactic Center exclude
almost the whole perturbatively reliable region for cuspy dark-matter profiles, through the continuum and,
on the upper branch, also through $\gamma$-ray lines. The model is viable only with a cored Galactic halo,
and CTA will probe most of it even then.

The dilaton phase transition is strongly supercooled and proceeds along $h=0$. The two DM branches exhibit different behavior in the phase transition. The transition tunnels and completes on the upper branch and
on part of the lower branch, and is triggered by the QCD condensate elsewhere. Its strength grows with
$(m_N/\meta)^4$, and 60\% of the reliable points give a LISA signal with ${\rm SNR}>10$. No gauge boson gains mass across the wall, so there is no
friction proportional to the Lorentz factor $\gamma$, and the walls of the strongest transitions run away. For the others, the
out-of-equilibrium friction of the inert doublet and the right-handed neutrinos gives walls ranging from
deflagrations and hybrids to detonations and ultra-relativistic walls. For the observable points the walls are fast
detonations or ultra-relativistic, so the signal is insensitive to the details.

Gravitational waves at
LISA, direct detection at DARWIN and $\gamma$-ray observations at CTA probe complementary parts of the viable
region: DARWIN mainly the lower branch, LISA and CTA mainly the upper one, and together 95\% of it.

\section*{Acknowledgments}
The authors are supported by the Estonian Research Council grants TARISTU24-TK10 and TARISTU24-TK3 and by the CoE
grant TK202 ``Foundations of the Universe''.

\appendix

\section{Field-dependent and thermal masses\label{app:veff}}

On the background of $H_1\to(0,h)/\sqrt2$, $H_2\to0$ and $S$, the thermal (Debye) masses of the scalars are
\begin{align}
\frac{\Pi_h}{T^2} &= \frac{3g_2^2+g'^2}{16}+\frac{\lambda_1}{2}+\frac{y_t^2}{4}+\frac{2\lambda_3+\lambda_4}{12}+\frac{\lHS}{24},\notag\\
\frac{\Pi_S}{T^2} &= \frac{\lHS}{6}+\frac{\lSe}{6}+\frac{\lambda_S}{4}+\frac{{\rm Tr}(Y_SY_S^\dagger)}{12},\notag\\
\frac{\Pi_2}{T^2} &= \frac{3g_2^2+g'^2}{16}+\frac{\lambda_2}{2}+\frac{2\lambda_3+\lambda_4}{12}+\frac{\lSe}{24},
\end{align}
for $h$, $S$ and $H_2$ respectively, with ${\rm Tr}(Y_SY_S^\dagger)=3Y_S^2$. The $(h,S)$ mass matrix is
\begin{equation}
\begin{pmatrix} 3\lambda_1h^2+\frac{\lHS}{2}S^2+\Pi_h & \lHS hS\\ \lHS hS & 3\lambda_SS^2+\frac{\lHS}{2}h^2+\Pi_S\end{pmatrix},
\end{equation}
the three Goldstones have $m_G^2=\lambda_1h^2+\frac{\lHS}{2}S^2+\Pi_h$, and the inert states have
$m_i^2=\frac{\lSe}{2}S^2+\Pi_2+\frac{c_i}{2}h^2$, with $c_i=\lambda_3+\lambda_4\pm\lambda_5$ for $H^0$ and
$A^0$ and $c_i=\lambda_3$ for $H^\pm$. The transverse gauge bosons have $m_W^2=\frac{g_2^2}{4}h^2$ and
$m_Z^2=\frac{g_2^2+g'^2}{4}h^2$. The longitudinal $W$ has $m_{W_L}^2=\frac{g_2^2}{4}h^2+c_Dg_2^2T^2$, and the
longitudinal $Z$ and photon have
\begin{equation}
  m^2_{Z,\gamma} = \frac{g_2^2+g'^2}{8}h^2+\frac{c_D}{2}(g_2^2+g'^2)T^2 
  \pm
  \sqrt{\Big[\frac{g_2^2-g'^2}{8}h^2+\frac{c_D}{2}(g_2^2-g'^2)T^2\Big]^2+\frac{g_2^2g'^2}{16}h^4},
\end{equation}
where $c_D=11/6+1/6=2$ for two doublets. Among the fermions we keep the top, $m_t^2=\frac{y_t^2}{2}h^2$, and
the right-handed neutrinos, $M_{N_i}^2=Y_S^2S^2$.
Replacing the Parwani daisy prescription~\cite{Parwani:1991gq} by that of Arnold and
Espinosa~\cite{Arnold:1992rz} raises $T_c$ by 3--11\%.


\bibliography{critIDM}

\end{document}